\documentclass[aps,pra,reprint,floatfix,groupedaddress,amsmath,amssymb]{revtex4-2}

\usepackage{graphicx}
\usepackage{bm}
\usepackage{braket}
\usepackage{array}
\usepackage[hidelinks]{hyperref}
\hypersetup{pdftitle={Hybrid qudit-qubit implementation of Shor's algorithm},
  pdfauthor={A. Lichtenstein, K. Goswami, P. Schmelcher}}
\newcommand{\ZOQ}{Center for Optical Quantum Technologies,
  University of Hamburg, Luruper Chaussee 149, 22761 Hamburg, Germany}

\begin{document}

\title{Hybrid qudit-qubit implementation of Shor's algorithm}

\author{Andreas Lichtenstein}
\email[Email: ]{andreas.lichtenstein@physik.uni-hamburg.de}
\affiliation{\ZOQ}

\author{Kapil Goswami}
\email[Corresponding author: ]{kapil.goswami@uni-hamburg.de}
\affiliation{\ZOQ}

\author{Peter Schmelcher}
\email[Email: ]{peter.schmelcher@uni-hamburg.de}
\affiliation{\ZOQ}

\date{\today}

\begin{abstract}
Shor's algorithm factors an integer by finding the period of a modular function. Its qubit implementation requires a control register large enough to resolve the phases that encode this period. In this work, we investigate whether higher-dimensional quantum systems (qudits) can reduce the size of the register while retaining the probability of finding the period. Exact simulations show that the target encoding leaves the ideal measurement probabilities unchanged once the register can store all possible remainders. This motivates a hybrid implementation with qudits in the control register and qubits in the target register. In one of the instances studied, the smaller qudit control register represents all the phases exactly, while the qubit control register represents only a subset exactly. For the same instance, the hybrid implementation requires one ninth as many controlled-phase gates in the inverse quantum Fourier transform as the qubit-only implementation. Across the instances studied, the hybrid implementation gives comparable order-finding probabilities with a smaller control register. A separate analysis examines the effect of coherent logical gate errors on both implementations. These results identify the control register as a practical starting point for using qudits in Shor's algorithm, with the physical resource reduction depending on the cost of the higher-dimensional gates and modular arithmetic.
\end{abstract}
\maketitle

\section{\label{sec:level1}Introduction}

Feynman proposed using quantum systems to simulate physical processes that are difficult to model on classical computers~\cite{feynman1982}. Quantum algorithms have been developed for applications ranging from cryptography~\cite{shor1997} and optimization~\cite{goswami2024rydberg,goswami2026tsp} to the simulation of molecules and materials~\cite{bauer2020chemistry}. Early examples include the Deutsch--Jozsa algorithm~\cite{deutschjozsa1992}, which in its single-query formulation~\cite{cleve1998} distinguishes a constant Boolean function from a balanced one that returns the same number of $0$s and $1$s, and Grover's algorithm, which offers a quadratic speedup for unstructured search~\cite{grover1996}. Variational approaches, such as the variational quantum eigensolver~\cite{Peruzzo2014} and the quantum approximate optimization algorithm~\cite{farhi2014}, use a classical optimizer to find suitable parameters of a quantum circuit.

Shor's algorithm factors an integer $N$, with a runtime that is polynomial in $\log N$, by reducing factoring to order finding~\cite{shor1994,shor1997}. For a base $a$ coprime to $N$, the order is the smallest positive integer $r$ for which $a^r\equiv1\pmod N$. The quantum part of the algorithm uses phase estimation to determine fractions of the form $s/r$, where \(s\) is an integer ranging from \(0\) to \(r-1\). The inverse quantum Fourier transform (QFT) converts the phase information into peaks in the measurement distribution of the control register, from which the order can be calculated. Since the security of widely used public-key cryptosystems such as RSA relies on the difficulty of factoring, Shor's algorithm has motivated efforts to understand the resources required for its implementation. Experimental demonstrations include the factorization of $15$~\cite{vandersypen2001,lanyon2007,monz2016} and a compiled implementation for $21$~\cite{martinlopez2012}. For comparison, Gidney and Eker{\aa} estimated that factoring a 2048-bit RSA integer in eight hours would require 20 million noisy qubits under their hardware assumptions~\cite{gidney2021}. Under the same assumptions, Gidney later lowered this estimate to fewer than one million noisy qubits and a runtime of less than one week~\cite{gidney2025}. This gap between current experimental implementations of Shor's algorithm and useful factorization motivates the search for more resource-efficient implementations~\cite{Preskill2018}. One possibility is to change how the control and target registers encode information.

A qudit is a quantum system with $d>2$ computational levels. Such multilevel systems are available in trapped ions, superconducting circuits, photons, and neutral atoms~\cite{wang2020}. A register of $n$ qudits has $d^n$ computational basis states, so increasing the dimension can reduce the number of physical systems required to encode a problem, while additional levels can also simplify individual operations. For example, three-dimensional qudits can reduce the gate count for Toffoli-type operations~\cite{ralph2007,lanyon2009,kiktenko2020}, such as flipping a target bit when both control bits are 1. Qudit encodings have also been explored in quantum algorithms for integer programming~\cite{goswami2024singleatom,goswami2025scalable} and in fault-tolerant computation, including error correction~\cite{gottesman1999} and magic-state distillation~\cite{campbell2012}. The practical question is whether a smaller register also requires fewer operations, and how accurately those operations can be implemented at higher qudit dimensions.
For Shor's algorithm, previous work has examined factoring with three-dimensional qudits~\cite{bocharov2017}, QFT-based arithmetic~\cite{pavlidis2021}, and qudit circuits for the QFT~\cite{zilic2007} and quantum phase estimation~\cite{parasa2011}. An order-finding circuit on two qudits of dimensions $d_1$ and $d_2$ has been proposed previously~\cite{zobov2008}, and Liu \textit{et al.} proposed a ternary implementation using the vibrational states of a trapped ion~\cite{liu2015}. The control and target registers play different roles in the order finding algorithm: the control register encodes the exponent $x$ and is measured to estimate the phase, while the target register stores the remainder $a^x\bmod N$. This distinction leads us to vary the qudit dimensions of the two registers independently and to ask whether qudits can reduce the resource count while maintaining the probability of finding $r$.

In this work, we compare the qubit implementation with registers of $n_1$ control qudits of dimension $d_c$ and $n_2$ target qudits of dimension $d_t$, with $d_c=2$ or $d_t=2$ denoting a qubit encoding. We perform exact simulations for $N=15$, $21$, $35$, and for $N=105$. Once the target register is large enough to store all possible remainders, changing $d_t$ leaves the ideal measurement probabilities unchanged. We therefore keep qubits in the target register and analyze how changing the qudit dimension $d_c$ in the control register affects order finding. The control-register dimension $Q_c=d_c^{n_1}$ sets the spacing $1/Q_c$ between measurable phases. For a given base $a$, all Fourier peaks align with measurement outcomes when the control-register dimension $Q_c$ is a multiple of the order $r$. For this alignment to hold for every base coprime to $N$, $Q_c$ must be a multiple of each of their orders, that is, of the Carmichael function $\lambda(N)$~\cite{carmichael1910}.
We find that varying $d_c$ changes the probability of finding $r$ only slightly, even when it reduces the size of the control register. For $N=35$ and $a=17$, for example, four six-dimensional control qudits place all twelve Fourier peaks exactly on measurement outcomes, whereas only four peaks align exactly for eleven control qubits. The smaller control register also requires fewer controlled-phase gates in the inverse QFT, $6$ instead of $55$. This example shows why qudits are worth considering even when the probability of finding the order is comparable. A suitable qudit dimension can reduce both the size of the control register and the estimated gate count while representing the phases that encode the order more precisely. The extent to which these reductions carry over to a physical implementation depends on the cost and fidelity of the higher-dimensional gates. We also study the effect of logical gate errors on the probability of finding the period.

In Sec.~\ref{sec_fundament}, we present Shor's algorithm for qubits, generalize it to qudits, and introduce the logical error model. In Sec.~\ref{sec_results}, the choice of register dimensions (Sec.~\ref{subsec_Register_Dimension}), the Fourier-peak structure and the dependence of the order-finding probability on $a$, $d_c$, and $n_1$ (Sec.~\ref{section_histograms}) are discussed. Resource requirements of both implementations are then compared in Sec.~\ref{Section_resources}, and the sensitivity to errors is discussed in Sec.~\ref{section_error}. Finally, Sec.~\ref{sec_conc} summarizes the results and gives an outlook.

\section{Theory\label{sec_fundament}}

In this section, first the order-finding circuit in Shor's algorithm is described while highlighting the roles of the control and target registers. The circuit is then generalized to qudits, allowing the qudit dimension to differ between the control and target registers. Finally, we introduce a simple error model to study how gate errors influence the probability of finding the order.

\subsection{Shor's algorithm with qubits\label{subsec_shor2d}}

\begin{figure*}[t]
    \centering
    \includegraphics[width=1\linewidth]{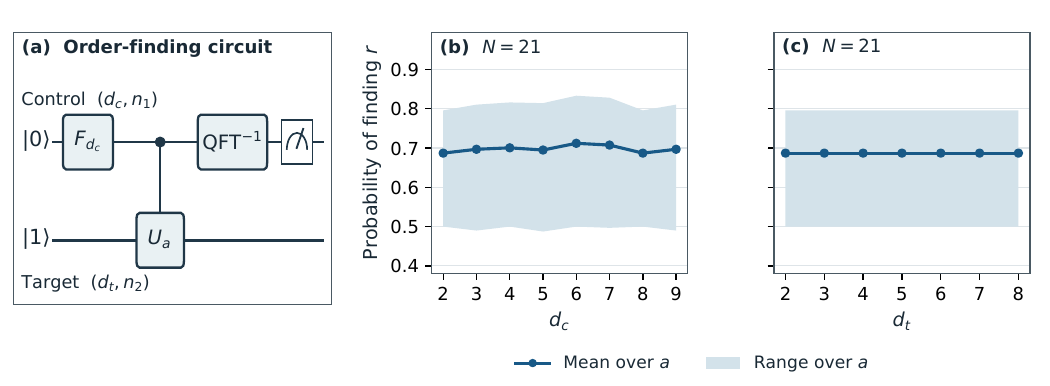}
    \caption{Register choice in hybrid order finding. (a) A local Fourier gate prepares each qubit or qudit in the control register in an equal superposition. Controlled modular exponentiation encodes the period, and the inverse QFT acts on the control register before measurement. (b,c) Probability of finding the order $r$ of the base $a$ modulo $N=21$ in one run. The order is the smallest positive integer $r$ satisfying $a^r\equiv 1\pmod N$. Panel (b) varies the qudit dimension $d_c$ in the control register, and panel (c) varies the qudit dimension $d_t$ in the target register. At each dimension, the line gives the mean over the $11$ bases $a$ coprime to $21$, and the shaded band spans the minimum and maximum. The mean probability varies slightly with $d_c$ and remains constant across the values of $d_t$ studied.}
    \label{compare_reg_dim}
\end{figure*}

In Shor's algorithm the factorization of an integer $N$ is done by order finding~\cite{shor1997} where the quantum part of the algorithm uses the QFT to extract the period of a modular function. First, choose an integer $a$, with $1<a<N$, and consider the function $f(x)=a^x\bmod N$. If the greatest common divisor of $a$ and $N$ is $1$, represented as $\gcd(a,N)=1$, then the period $r$ is the smallest positive integer satisfying $f(x+r)=f(x)$ or, equivalently, $a^r\equiv 1\pmod N$. Once $r$ is known, the nontrivial factors of $N$ can be calculated for even $r$ and $a^{r/2}\not\equiv -1\pmod N$. Under these conditions, two nontrivial factors of $N$ are given by
\begin{equation}
p=\gcd(a^{r/2}-1,N),\qquad
q=\gcd(a^{r/2}+1,N).
\end{equation}
The choice of $a$ is made classically. If $\gcd(a,N)>1$, a nontrivial factor of $N$ has already been found; otherwise, the order-finding procedure is performed to determine $r$. The probability of obtaining the period depends on the choice of $a$~\cite{shor1997}. The order-finding circuit in Fig.~\ref{compare_reg_dim}(a) consists of a control register and a target register. The Hilbert-space dimension gives the number of orthogonal basis states of a register. For the two registers, these dimensions are
\begin{equation}
Q_c=d_c^{n_1}\qquad \text{and} \qquad Q_t=d_t^{n_2},
\label{eq:dims}
\end{equation}
where $d_c$ and $d_t$ denote the qudit dimensions in the control and target registers, respectively, and $n_1$ and $n_2$ are the corresponding register sizes. In the qubit case, $d_c=d_t=2$, so $Q_c=2^{n_1}$ and $Q_t=2^{n_2}$~\cite{nielsen2010}.

The registers are initialized in the computational basis state $\ket{\psi_1}=\ket{0}_c^{\otimes n_1}\otimes\ket{0\ldots01}_t$, where subscripts $c$ and $t$ denote qubits belonging to the control and target registers, respectively.
A Hadamard gate on each control qubit prepares the control register in an equal superposition of its computational basis states. For a single qubit, its action is
\begin{equation}
\hat{H}\ket{0}=\frac{1}{\sqrt{2}}(\ket{0}+\ket{1}).
\end{equation}
In terms of the Pauli operators, $\hat{H}=(\hat{X}+\hat{Z})/\sqrt{2}$. After preparation, the joint state is
\begin{equation}
\ket{\psi_2}=\frac{1}{\sqrt{Q_c}}\sum_{x=0}^{Q_c-1}\ket{x}_c\otimes \ket{0\ldots01}_t.
\end{equation}
The sum runs over all \(Q_c\) computational basis states of the full control register, each with equal amplitude. Each \(\ket{x}_c\) denotes a product state of all \(n_1\) control qubits or qudits, with their individual basis labels given by the digits of \(x\) in binary for qubits or in base \(d_c\) for qudits.
The main operation in Shor's algorithm is modular exponentiation, which implements the unitary transformation
\begin{equation}
U_f:\ket{x}_c\ket{1}_t
\longmapsto
\ket{x}_c\ket{a^x\bmod N}_t.
\end{equation}
It is built from the modular multiplication $U_a\ket{y}_t=\ket{ay\bmod N}_t$ for $y<N$, with $U_a$ acting trivially for $y\geq N$.
For the binary control register, the integer $x$ can be represented as
\begin{equation}
x=\sum_{j=0}^{n_1-1}x_j2^j
\qquad x_j\in\{0,1\}.
\end{equation}
Modular exponentiation can then be decomposed as
\begin{equation}
a^x\bmod N
=
\left[\prod_{j=0}^{n_1-1}
\left(a^{2^j}\bmod N\right)^{x_j}\right]\bmod N.
\label{modexp-binary}
\end{equation}
With the constants $a_j=a^{2^j}\bmod N$, the corresponding unitary operation can be written as
\begin{equation}
U_a^x=\prod_{j=0}^{n_1-1}(U_{a_j})^{x_j}.
\end{equation}
The constants $a_j$ are calculated classically by repeated squaring,
$a_{j+1}=a_j^2\bmod N$.
Hence, the quantum circuit implements $n_1$ controlled modular multiplications by fixed classical constants $a_j$, each controlled by the corresponding qubit $x_j$~\cite{shor1994,nielsen2010}.

Since $\gcd(a,N)=1$, all powers $a_j$ are coprime to $N$, ensuring that multiplication by these constants modulo $N$ is reversible and can be implemented as a unitary operation. At a lower circuit level, these operations can be decomposed into reversible modular arithmetic circuits using controlled additions and elementary gates~\cite{vedral1996,beckman1996}.
After the controlled modular exponentiation, the state of the two registers is
\begin{equation}
\ket{\psi_3}=\frac{1}{\sqrt{Q_c}}\sum_{x=0}^{Q_c-1}\ket{x}_c\ket{a^x\bmod N}_t.
\label{state_psi}
\end{equation}
Measuring the target register is one way to obtain a periodic state in the control register, although this measurement is not strictly necessary, since measurements can be performed at the end of the circuit~\cite{nielsen2010}. If the measured target value is $a^{x_0}\bmod N$, with $0\leq x_0<r$, the control register collapses to
\begin{equation}
\ket{\chi}= \frac{1}{\sqrt{M}}\sum_{m=0}^{M-1}\ket{x_0+mr}_c\qquad
M\simeq\frac{Q_c}{r},
\label{eq:periodic-state}
\end{equation}
where $M$ is the number of exponents $x_0+mr$ smaller than $Q_c$. The occupied computational basis states are separated by $r$.
Applying the inverse QFT $\hat{F}_{Q_c}^{\dagger}$ to the control register produces peaks in the measurement distribution. Its action on the state is
\begin{align}
\ket{\psi_{4}}&=(\hat{F}_{Q_c}^{\dagger}\otimes \hat{I}_t)\ket{\psi_3} \\&=\frac{1}{Q_c}\sum_{y=0}^{Q_c-1}\sum_{x=0}^{Q_c-1}e^{-2\pi ixy/Q_c}\ket{y}_c\ket{a^x\bmod N}_t.
\label{eq:psi4-qubit}
\end{align}
Measuring the control register gives an integer $y$ and classical postprocessing expands $y/Q_c$ as a continued fraction. Its successive truncations give rational approximations whose denominators are the candidate periods~\cite{nielsen2010,hardy1968}.
The amplitude associated with an outcome $y$ is
\begin{equation}
A(y)=\frac{1}{\sqrt{M Q_c}}\sum_{m=0}^{M-1}e^{-2\pi i(x_0+mr)y/Q_c}.
\end{equation}
The corresponding measurement probability is
\begin{equation}
P(y)=\frac{1}{M Q_c}\left|\sum_{m=0}^{M-1}e^{-2\pi i mry/Q_c}\right|^2.
\end{equation}
Evaluating the geometric sum results in
\begin{equation}
P(y)=\frac{1}{M Q_c}\frac{\sin^2(\pi Mry/Q_c)}{\sin^2(\pi ry/Q_c)}.
\label{eq:peaks}
\end{equation}
This expression holds for $ry/Q_c\notin\mathbb{Z}$; when $ry/Q_c$ is an integer, $P(y)=M/Q_c$. The phase factor associated with $x_0$ drops out of the probability. The peaks occur when $ry/Q_c$ is close to an integer $s$, so that
\begin{equation}
\frac{y}{Q_c}\approx\frac{s}{r}
\qquad
s\in\{0,\ldots,r-1\}.
\label{eq:peak-position}
\end{equation}
Thus, the peak positions in the Fourier basis encode the period $r$.
For $Q_c\geq N^2$, an outcome $y$ at the nearest integer to $sQ_c/r$ gives an approximation to $s/r$ with error at most $\frac{1}{2Q_c}<\frac{1}{2r^{2}}$, since $r<N$. This accuracy is sufficient for continued fractions to recover $s/r$ in lowest terms, and its denominator gives the full period $r$ when $\gcd(s,r)=1$~\cite{shor1997,hardy1968}. If $s$ and $r$ share a common factor or the measurement gives an insufficiently accurate approximation, the procedure can be repeated. The candidate period is checked classically using $a^r\equiv1\pmod N$. When $r$ divides $Q_c$, the control-register distribution has $r$ equally probable peaks at $y=sQ_c/r$, with $s=0,\ldots,r-1$. A single measurement yields the full order through continued fractions when $\gcd(s,r)=1$.
Once a valid period satisfying the factorization conditions has been found, the nontrivial factors of $N$ are calculated using the greatest common divisors given above.
When $r$ divides $Q_c$, the probability of recovering $r$ directly is $\varphi(r)/r$, where Euler's totient function $\varphi(r)$ counts the values of $s$ coprime to $r$. Testing small multiples of the candidate denominator also recovers $r$ from outcomes with $\gcd(s,r)>1$, which raises this probability to $1-1/r$ (Sec.~\ref{sec_results}). More generally, repeated measurements and classical postprocessing allow Shor's algorithm to factor $N$ in time polynomial in its bit length $\log_2 N$. This gives a superpolynomial speedup over the best known classical general-purpose factoring algorithms~\cite{shor1997}.

\subsection{Generalization of the order-finding algorithm to qudits \label{subsec_gen_to_d}}
Quantum information can be encoded in higher-dimensional systems, known as qudits~\cite{gottesman1999,muthukrishnan2000}. A qudit is described by a $d$-dimensional Hilbert space and a typical qudit state can be expressed as
\begin{equation}
\ket{\psi}=\sum_{j=0}^{d-1}\alpha_j\ket{j}\qquad
\sum_{j=0}^{d-1}|\alpha_j|^2=1.
\end{equation}
For $d=2$, this expression reduces to the conventional qubit representation. For $d>2$, each quantum system provides more computational basis states and can represent a larger local state space~\cite{wang2020,muthukrishnan2000}.
The same order-finding procedure applies to qudits where the objective remains to determine the order $r$ of $a$ modulo $N$, defined as the smallest positive integer satisfying $a^r\equiv1\pmod N$.
The algorithm still relies on modular exponentiation, quantum phase estimation, and the inverse quantum Fourier transform ($\hat{F}_Q^{\dagger}$)~\cite{shor1997,kitaev1995,cleve1998}. 

\subsubsection{Required qudit operators}
For Shor's algorithm, the computational basis, the elementary gates, and the implementation of the Fourier transform depend on the chosen qudit dimension $d$~\cite{wang2020,muthukrishnan2000}.
Increasing the qudit dimension changes how the modular function is represented and evaluated~\cite{wang2020,bocharov2017}. In our implementation, the control and target registers can use different qudit dimensions while evaluating the same modular function.
The fundamental single-qudit operations are the generalized Pauli operators $\hat{X_d}$ and $\hat{Z_d}$, defined as
\begin{equation}
    \hat{X_d}\ket{j}=\ket{j+1\bmod d},\
    \hat{Z_d}\ket{j}=\omega^j\ket{j},
\end{equation}
where $\omega=e^{2\pi i/d}$ is a $d$th root of unity, so its first $d$ powers give $d$ equally spaced phases~\cite{schwinger1960,wang2020}. 
The generalized operator $\hat{X_d}$ cyclically shifts the computational basis states, whereas $\hat{Z_d}$ introduces a state-dependent phase factor. These operators are the higher-dimensional analogs of the Pauli $\hat{X}$ and $\hat{Z}$ matrices used in qubit systems~\cite{schwinger1960,muthukrishnan2000}.
For $d>2$, the generalized Pauli operators are unitary but not Hermitian. This distinction is crucial when adapting qubit gate constructions to higher dimensions~\cite{wang2020}. The operators satisfy $\hat{X_d}^{d}=\hat{Z_d}^{d}=I$ and $\hat{Z_d}\hat{X_d}=\omega\hat{X_d}\hat{Z_d}$.
These relations establish the generalized Pauli algebra and provide the mathematical foundation for constructing higher-dimensional quantum gates~\cite{schwinger1960,wang2020}.

\begin{table*}[t]
\caption{Qubit and hybrid qudit-qubit implementations of Shor's algorithm.
Here $f(x)=a^x\bmod N$, and the target ket $\ket{1}_t$ encodes the integer one. Initialization starts from all zeros. $U_a$ multiplies the target by $a$ modulo $N$;
$C_j(V)$ applies $V^k$ when control digit $j$ equals $k$.
$P_2\in\{X,Y,Z\}$ for a qubit. For a control qudit, $P_{d_c}=(W+W^\dagger)/2$ with $W=X_{d_c}^{u}Z_{d_c}^{v}$.
The resource count uses the model of Eq.~\eqref{gate_calc} and treats each controlled modular block as one gate. \(G\) denotes the ideal gate and \(E=e^{i\epsilon P}\) denotes a coherent error rotation applied after \(G\), with amplitude \(\epsilon\) and Hermitian generator \(P_2\) for qubits or \(P_{d_c}\) for qudits.}
\label{tab:shor_qubit_qudit}
\centering
\small
\setlength{\tabcolsep}{6pt}
\renewcommand{\arraystretch}{1.35}
\begin{tabular}{l|l|l|l}
\hline\hline
\textbf{Step} & \textbf{State or quantity} & \textbf{Qubits} & \textbf{Hybrid qudit-qubit} \\
\hline
Information carriers & Control / target & Qubits / qubits & Qudits / qubits \\
Registers & $(Q_c,Q_t)$ & $(2^{n_1},2^{n_2})$ & $(d_c^{n_1},2^{n_2})$ \\
Base selection & $1<a<N$ & $\gcd(a,N)=1$ & $\gcd(a,N)=1$ \\
\hline
$\ket{\psi_1}$: initialization & $\ket{0}_c^{\otimes n_1}\ket{1}_t$ &
$X$ on target bit $0$ & $X$ on target bit $0$ \\
$\ket{\psi_2}$: superposition & $Q_c^{-1/2}\sum_x\ket{x}_c\ket{1}_t$ &
$H^{\otimes n_1}$ on control & $F_{d_c}^{\otimes n_1}$ on control \\
$\ket{\psi_3}$: modular powers & $Q_c^{-1/2}\sum_x\ket{x}_c\ket{f(x)}_t$ &
$\prod_j C_j(U_a^{2^j})$ & $\prod_j C_j(U_a^{d_c^j})$ \\
$\ket{\psi_4}$: inverse QFT & $(F_{Q_c}^{\dagger}\otimes I_t)\ket{\psi_3}$ &
$F_{2^{n_1}}^{\dagger}$ on control & $F_{d_c^{n_1}}^{\dagger}$ on control \\
\hline
Readout & $y/Q_c\approx s/r$ & $(\ket{y}\!\bra{y})_c\otimes I_t$ & $(\ket{y}\!\bra{y})_c\otimes I_t$ \\
Order recovery & Candidate denominator & Continued fractions & Continued fractions \\
Factor extraction & Even $r$, $a^{r/2}\not\equiv-1\pmod N$ &
$\gcd(a^{r/2}\!\pm\!1,N)$ & $\gcd(a^{r/2}\!\pm\!1,N)$ \\
\hline
Coherent gate error & $G\mapsto E G$ & $E=e^{i\epsilon P_2}$ & $E=e^{i\epsilon P_{d_c}}$ \\
Resources ($N=21$) & Control systems / gates & 9 qubits / 67 & 4 five-dimensional qudits / 20 \\
\hline\hline
\end{tabular}
\end{table*}

\subsubsection{Shor's algorithm with qudits}

As in the qubit implementation, we initialize the control register in
$\ket{0}_c^{\otimes n_1}$ and the target register of size $n_2$ in the state $\ket{0\ldots01}_t$
encoding the integer $1$. The initial state is
\begin{equation}
\ket{\psi_1}=\ket{0}_c^{\otimes n_1}\otimes\ket{0\ldots01}_t.
\end{equation}
For qubits, a Hadamard gate on each control qubit prepares an equal
superposition. Its generalization to a $d$-dimensional system is the
local Fourier gate $F_d$, defined as
\begin{equation}
F_d\ket{j}=\frac{1}{\sqrt{d}}\sum_{k=0}^{d-1}\omega^{jk}\ket{k},
\qquad \omega=e^{2\pi i/d}.
\label{Had_d}
\end{equation}
Applying $F_{d_c}$ to each of the $n_1$ control qudits gives
\begin{equation}
\ket{\psi_2}=
\frac{1}{\sqrt{Q_c}}\sum_{x=0}^{Q_c-1}\ket{x}_c\ket{0\ldots01}_t,
\qquad Q_c=d_c^{n_1}.
\end{equation}
As summarized in Table~\ref{tab:shor_qubit_qudit}, this state
has the same form in both implementations, with $F_2=H$ in the qubit
case.
The next step is controlled modular exponentiation. In a qudit control
register, the exponent $x$ is expressed in base $d_c$ as
\begin{equation}
x=\sum_{j=0}^{n_1-1}x_jd_c^j,
\qquad x_j\in\{0,\ldots,d_c-1\}.
\end{equation}
With the classically computed constants $a_j=a^{d_c^j}\bmod N$, the
modular function becomes
\begin{equation}
a^x\bmod N=
\left(\prod_{j=0}^{n_1-1}a_j^{x_j}\right)\bmod N.
\label{modexp-qudit}
\end{equation}
A control digit in state $\ket{k}$ selects multiplication of the
target by $a_j^k$ modulo $N$. For a qubit, $k=0$ selects the identity
and $k=1$ selects multiplication by $a_j$. A qudit can select any of
the $d_c$ powers, as shown in Table~\ref{tab:shor_qubit_qudit}. After
the controlled modular operations, the resulting state is
\begin{equation}
\ket{\psi_3}=
\frac{1}{\sqrt{Q_c}}\sum_{x=0}^{Q_c-1}
\ket{x}_c\ket{a^x\bmod N}_t.
\end{equation}

Finally, the inverse QFT $F_{Q_c}^{\dagger}$ acts on the full control
register. The resulting joint state is
\begin{equation}
\begin{aligned}
\ket{\psi_4}
&=(F_{Q_c}^{\dagger}\otimes I_t)\ket{\psi_3} \\
&=\frac{1}{Q_c}\sum_{x=0}^{Q_c-1}\sum_{y=0}^{Q_c-1}
e^{-2\pi ixy/Q_c}\ket{y}_c\ket{a^x\bmod N}_t .
\end{aligned}
\label{qft_d}
\end{equation}
Measuring the control register gives an integer $y$, with peaks near
$y/Q_c=s/r$ as in Eq.~\eqref{eq:peak-position}. Changing $d_c$ changes
the register dimension $Q_c$ and the spacing $1/Q_c$
between measurable phases. The order $r$ is recovered using the same
continued-fraction procedure and classical checks described in
Sec.~\ref{subsec_shor2d}~\cite{shor1997,nielsen2010}.

\subsubsection{Comparison of qudit and qubit implementations}

The circuit and phase rotations for implementing the algorithm depend on the register dimension and gate set~\cite{wang2020,pavlidis2021,zilic2007}. Both implementations use superposition, controlled modular exponentiation, and the inverse QFT for phase estimation to determine the order of $a$ modulo $N$~\cite{shor1997,kitaev1995,cleve1998}.
In a qubit control register, each qubit provides two computational basis states, giving $Q_c=2^{n_1}$, whereas a qudit control register gives $Q_c=d_c^{n_1}$ [Eq.~\eqref{eq:dims}]. A higher-dimensional control register can represent a given computational space using fewer qudits~\cite{wang2020,bocharov2017}. For example, an eight-qubit register and a register of four ququarts (four-level systems) both have a total computational dimension of $2^8=4^4=256$.
Both registers have the same number of basis states; however, the ququart register uses fewer qudits, while its multilevel gates have different implementation requirements~\cite{bullock2005,wang2020}.

The higher-dimensional representation can reduce the number of quantum systems required for the control register and may reduce the circuit complexity of operations such as the QFT. However, this does not automatically guarantee a reduction in the total number of physical operations, since multi-level controlled gates can require more complicated implementations. The actual resource requirements depend on the feasible native gates and the decomposition used to implement the algorithm~\cite{bocharov2017,bullock2005,pavlidis2021}. The advantages of qudits depend on the physical architecture and the error mechanisms~\cite{wang2020}.
Hence, we study how the choice of control and target registers affects the performance of Shor's algorithm.

\subsection{Logical error analysis\label{subsec_error}}

As is the case for any algorithmic implementation, errors in quantum gates can affect measurement outcomes~\cite{nielsen2010}. For qubits, the Pauli operators $\hat{X}$ and $\hat{Z}$ describe bit and phase flips, respectively, while $\hat{Y}$ combines the two up to a phase. Coupling to the environment can affect the outcome of Shor's algorithm~\cite{miquel1996}. Imperfect gate control can also introduce coherent errors~\cite{wallman2016}. Here, we model coherent errors at the logical level by the unitary rotation
\begin{equation}
    E(\epsilon)=e^{i\epsilon P},
    \label{e-1}
\end{equation}
where $\epsilon$ is the error amplitude and $P=P^\dagger$ is the
generator of the rotation. For qubits, we choose
$P\in\{\hat{X},\hat{Y},\hat{Z}\}$. Since $P^2=I$, the error operator
reduces to $E(\epsilon)=\cos(\epsilon)I+i\sin(\epsilon)P$.

For qudits, we define $W_{u,v}=X_d^u Z_d^v$, where
$u,v\in\{0,\ldots,d-1\}$, and use its Hermitian part as the generator,
\begin{equation}
    P_d=\frac{W_{u,v}+W_{u,v}^{\dagger}}{2}.
    \label{P_error}
\end{equation}
If $\lambda_\ell$ are the distinct eigenvalues of $P_d$ and
$\Pi_\ell$ are the projectors onto the corresponding eigenspaces,
the error operator is
\begin{equation}
    E(\epsilon)=\sum_{\ell}e^{i\epsilon\lambda_\ell}\Pi_\ell.
    \label{e-2}
\end{equation}
Since the eigenvalues of $P_d$ are the cosines of the eigenphases of $W_{u,v}$, a qudit error is on average weaker than a qubit Pauli error with the same $\epsilon$: for small $\epsilon$ and $d=3,\ldots,9$, its gate infidelity, averaged over the pairs $(u,v)$ that give a nontrivial generator, is $0.50$--$0.60$ times that of a qubit Pauli error.
Each affected gate $G$ is replaced by $E(\epsilon)G$ (Table~\ref{tab:shor_qubit_qudit}). We vary the error amplitude over $\epsilon\in[-0.5,0.5]$, including negative values, and Figs.~\ref{error-gates} and~\ref{app:prep} show the amplitudes $0.01\leq|\epsilon|\leq0.5$ on a logarithmic axis.

\begin{figure*}[t]
    \centering
    \includegraphics[width=1\linewidth]{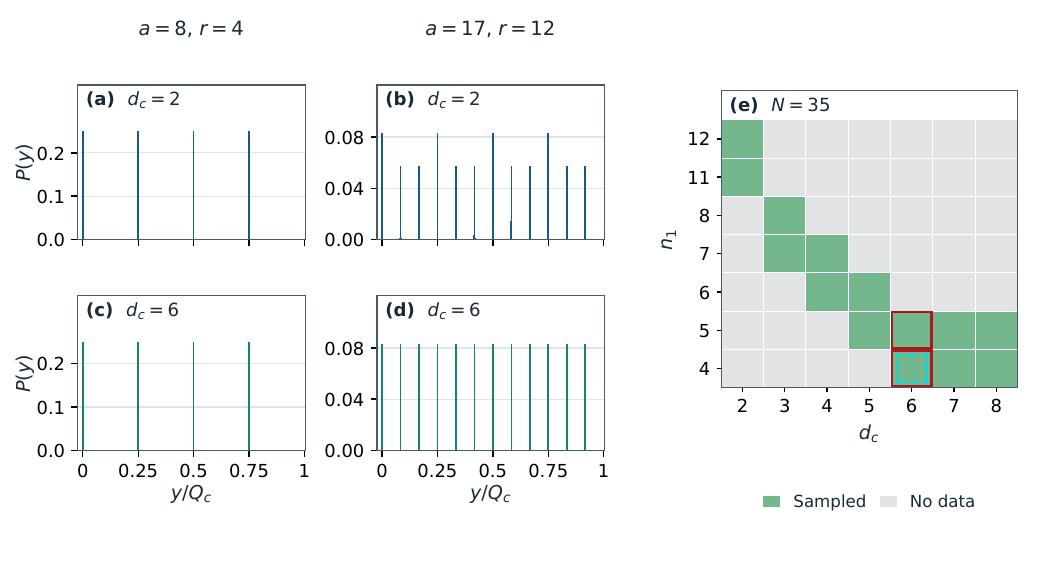}
    \caption{Fourier-peak alignment and register choice for $N=35$. Panels (a,b) use eleven control qubits ($Q_c=2048$), and (c,d) use four six-dimensional qudits in the control register ($Q_c=1296$). The histograms give the probability $P(y)$ of measuring outcome $y$, plotted against the phase $y/Q_c$. (e) Register configurations $(d_c,n_1)$ sampled for $N=35$. Green cells mark sampled configurations, and gray cells indicate no data. Solid red outlines mark $(6,4)$ and $(6,5)$, which share the highest reported probability of finding $r$ ($0.790$), averaged over the $23$ bases $1<a<35$ coprime to $35$. The dashed cyan outline marks $(6,4)$, the sampled configuration with the smallest control-register dimension $Q_c$ satisfying Eq.~\eqref{Q_bed}.}
    \label{DistN35}
\end{figure*}
\section{Results\label{sec_results}}

We simulate the algorithm described in Sec.~\ref{sec_fundament} for different values of $N$, $a$, $d_c$, $d_t$, $n_1$, and $n_2$. For the control register of dimension $Q_c=d_c^{n_1}$, we use the size condition~\cite{shor1997}
\begin{equation}
    N^{2}\leq Q_c.
    \label{Q_bed}
\end{equation}
We initialize the control register in $\ket{0}_c^{\otimes n_1}$ and the target register in the state $\ket{0\ldots01}_t$ encoding the integer $1$. We apply the tensor product of $n_1$ local Fourier gates [Eq.~\eqref{Had_d}] to the control register, followed by controlled modular exponentiation [Eqs.~\eqref{modexp-binary} and~\eqref{modexp-qudit}]. After applying the inverse QFT [Eq.~\eqref{qft_d}], we obtain the control-register distribution $P(y)=\sum_j|\braket{y,j|\psi_4}|^2$. Classical postprocessing expands $y/Q_c$ in continued fractions~\cite{hardy1968} and takes the last convergent $s'/r'$ with $r'<N$. Since a common factor of $s$ and $r$ only reduces the denominator, we test $r'$ and its multiples $kr'<N$ and accept the smallest of them that satisfies $a^{kr'}\equiv1\pmod N$ as the order. An outcome $y$ is successful when this procedure returns $r$, and the probability of finding $r$ per run is the sum of $P(y)$ over the successful outcomes. When $r$ divides $Q_c$, every peak with $s\neq0$ is successful, so this probability is $1-1/r$ rather than the value $\varphi(r)/r$ for direct recovery (Sec.~\ref{subsec_shor2d}).
 A higher probability reduces the number of repetitions needed for order finding.

\subsection{Register dimension\label{subsec_Register_Dimension}}

In order to study the effect of qudit encoding on the two registers of the algorithm, we vary the qudit dimensions in the control and target registers independently. For $N=21$, changing $d_c$ can increase or decrease the success probability, depending on the base $a$ [Fig.~\ref{compare_reg_dim}(b)]. Varying $d_t$ leaves the probability unchanged [Fig.~\ref{compare_reg_dim}(c)]. Once the target register can represent all possible values ($Q_t=d_t^{n_2}\geq N$, which holds for every target register used here), the qudit dimension $d_t$ in the target register does not affect the period encoded in the control register. This follows from Eq.~\eqref{eq:psi4-qubit}: $P(y)$ depends on the target register only through the inner products of the states $\ket{a^x\bmod N}_t$, which are orthonormal for any such encoding. The corresponding scans for $N=15$ show the same distinction (Fig.~\ref{app:reg15}). Hence, we keep qubits in the target register and vary the qudit dimension of the control register in the remainder of the analysis.

\begin{figure*}[t]
    \centering
    \includegraphics[width=1\linewidth]{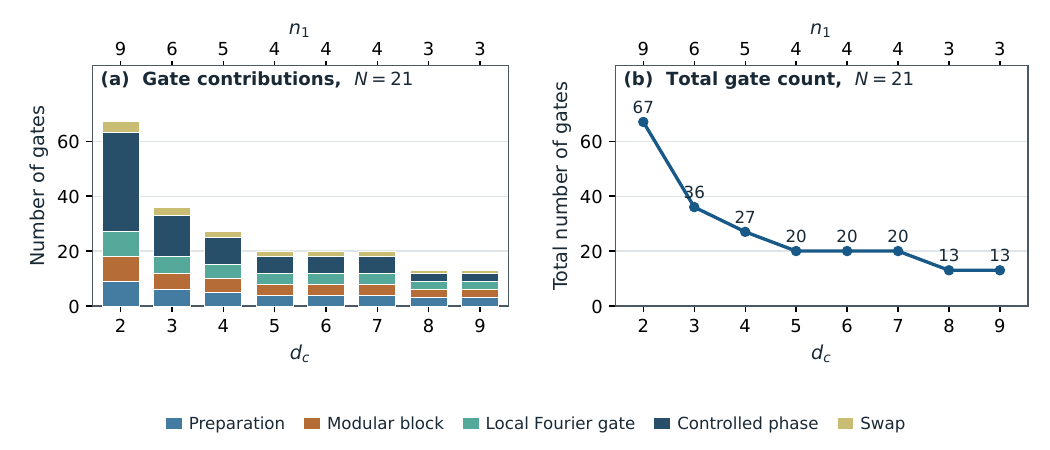}
    \caption{Estimated gate counts in the model of Eq.~\eqref{gate_calc} for $N=21$ at the smallest $n_1$ satisfying $d_c^{n_1}\geq N^2$. (a) Contributions by gate type. (b) Total number of gates. The lower axes give the qudit dimension $d_c$ in the control register, and the upper axes give the number of control systems $n_1$. Each control qubit or qudit contributes one controlled modular multiplication, counted as a single gate. The largest reduction comes from controlled-phase gates in the inverse QFT.}
    \label{Gates}
\end{figure*}

\subsection{Probability histograms\label{section_histograms}}
We examine the control-register measurement distribution $P(y)$ to understand how the qudit dimension $d_c$ in the control register affects the recovery of the order $r$. After modular exponentiation, the target values repeat at intervals of $r$ in the control register. The inverse QFT converts this periodicity into peaks near the phases $y/Q_c=s/r$, with $s=0,\ldots,r-1$ [Eq.~\eqref{eq:peak-position}]. A single run gives one outcome $y$, from which we estimate $s/r$ by continued fractions. The spacing between peaks gives the order $r$ from the histogram, while the probability concentrated near each peak determines how often the corresponding phase can be recovered in a single run. We plot the distributions against $y/Q_c$ to compare registers of different sizes. For each $d_c$, we first choose the smallest $n_1$ satisfying Eq.~\eqref{Q_bed}.

The case $N=35$ shows two ways in which a qudit control register can be useful [Fig.~\ref{DistN35}(a)--(d)]. For $a=8$, the order is $r=4$, which divides both the qubit register dimension $Q_c=2^{11}=2048$ and the qudit register dimension $Q_c=6^4=1296$. Both registers give four equally weighted peaks at the same phases. In this case, four six-dimensional qudits in the control register produce the same measurement distribution as a qubit control register with eleven qubits.
For $a=17$, the order increases to $r=12$, so the choice of $d_c$ also affects how precisely the register represents the phases and thereby the period $r$. In the qubit register, only four of the twelve ideal peak positions coincide with integer outcomes. These correspond to $s=0,3,6,9$, for which $s/12$ reduces to $0$, $1/4$, $1/2$, and $3/4$, whose denominators divide $2048$. The peaks for $s=1,5,7,11$, from which the full order can be found directly, are spread over neighboring outcomes. For example, the ideal position for $s=1$ lies at $y=2048/12$, between $170$ and $171$. Measuring $y=171$ still gives a phase sufficiently close to $1/12$ for continued fractions to recover the order. In the six-level register, $12$ divides $1296$, so the same phase occurs exactly at $y=108$. All four phases that give the full order are represented exactly in this smaller register.

The dependence on the qudit dimension $d_c$ in the control register can be understood from the ideal peak positions $y_s=sQ_c/r$. For a given $N$ and $a$, exactly $\gcd(r,Q_c)$ of the $r$ peak positions coincide with integer measurement outcomes. In particular, the peaks with $\gcd(s,r)=1$, from which the full order can be recovered directly, align exactly when the control-register dimension \(Q_c=d_c^{n_1}\) is a multiple of the order \(r\). For $N=35$ and $a=17$, the order is $r=12$. Since the control-register dimension $Q_c=6^4=1296$ is a multiple of $12$, all twelve Fourier peaks fall exactly on integer measurement outcomes. A binary register can approximate the same phases increasingly closely as $n_1$ grows, although only four peak positions align exactly. Thus, an optimal qudit dimension in the control register can give sharper peaks with fewer resources. Although the order is unknown in advance, this criterion explains the observed dependence on $d_c$ for the instances studied.
When $r$ divides $Q_c$, each of the $r$ peaks has probability $1/r$. The probability of a nonzero outcome is then $1-1/r$, whereas direct recovery of the full order requires $\gcd(s,r)=1$. For $r=12$, the four coprime values of $s$ give a single-run probability of $4/12=1/3$ for direct recovery. With the multiple test described in Sec.~\ref{sec_results}, all eleven nonzero peaks recover $r$, giving $11/12$. When a peak falls between outcomes, several nearby values of $y$ can still yield the same denominator. The relevant comparison is thus the total probability of the outcomes that recover $r$. The corresponding histograms for $N=15$, $21$, and $105$ are shown in Figs.~\ref{DistN15}--\ref{DistN105} of the appendix.

Taken together, these results show that a suitable qudit dimension $d_c$ in the control register can reduce the number of control systems while preserving the periodic structure of the measurement distribution. When $Q_c=d_c^{n_1}$ is a multiple of the order $r$, each Fourier peak falls on a single measurement outcome. 

The histograms show how the register dimension affects the Fourier peaks for a given base $a$. We now examine whether a choice of $(d_c,n_1)$ performs well across different bases. Since the order $r$ depends on $a$, we give each base coprime to $N$ equal weight ($7$, $11$, and $23$ bases for $N=15$, $21$, and $35$) and compare the mean probability of finding $r$ for the same set of bases at each register configuration.
Figure~\ref{DistN35}(e) shows this comparison for $N=35$. Among the configurations studied, four six-dimensional qudits in the control register give the smallest register dimension satisfying $Q_c\geq N^2$, with $Q_c=6^4=1296$. This configuration also has the highest mean probability, although the gain is small: the mean is $0.790$ at $d_c=6$ and ranges from $0.778$ to $0.786$ at the other qudit dimensions studied in the control register. The result is consistent with the peak alignment discussed above. Every order modulo $35$ divides $12$, and $1296$ is a multiple of $12$, so the Fourier peaks align for every base coprime to $35$.
For $N=15$ and $21$, the smallest sampled register and the highest mean probability occur at different configurations (Fig.~\ref{Heat}). 

Thus, a specific qudit dimension $d_c$ in the control register can give a smaller control register size while maintaining or slightly improving the mean probability of finding $r$. Since the probabilities differ only slightly across dimensions, we next compare the size of the control register and required number of gates for different implementations.

\begin{figure*}[t]
    \centering
    \includegraphics[width=.99\linewidth]{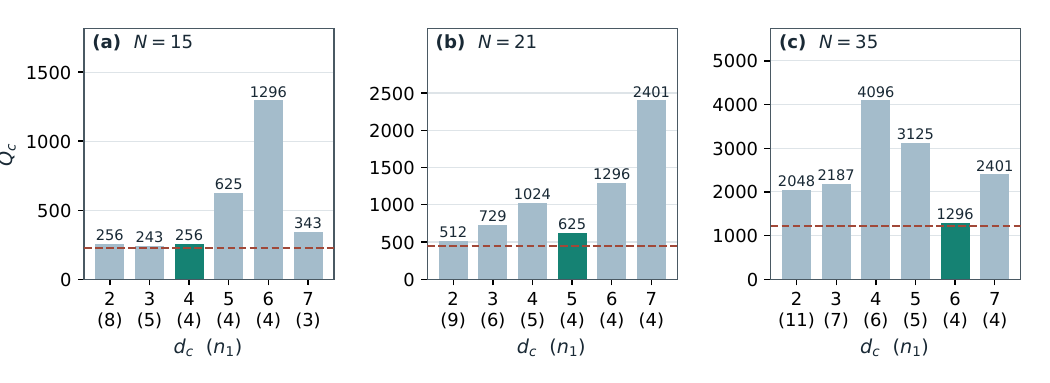}
    \caption{Control-register dimension $Q_c$ as a function of $d_c$ for $N=15$, $21$, and $35$. Each bar uses the smallest register size $n_1$ satisfying $Q_c\geq N^2$, shown in parentheses. Dashed lines mark $N^2$. Teal bars mark the four-qudit registers with $d_c=\lceil\sqrt{N}\rceil$.}
    \label{3dplotgates}
\end{figure*}

\subsection{Resources \label{Section_resources}}

The previous results show that a qudit control register can give an order-finding probability comparable to that of a qubit control register. We now examine how increasing the qudit dimension $d_c$ in the control register affects its size and the estimated gate count. A smaller register may be advantageous in experiments where each qubit or qudit must be individually controlled~\cite{lanyon2009,low2020}.

For each $d_c$, we choose the smallest control-register size $n_1$ satisfying $Q_c=d_c^{n_1}\geq N^2$, which gives $n_1=\lceil\log_{d_c}(N^2)\rceil$. We use a simplified gate-count model in which each local Fourier gate, controlled-phase gate, swap, and controlled modular multiplication counts as one operation. We count one controlled modular multiplication per qubit or qudit in the control register, giving $N_{\mathrm{CU}}=n_1$. This estimate excludes the elementary gates used to carry out the modular arithmetic.
With this convention, the contributions from state preparation, controlled modular exponentiation, and the inverse QFT are
\begin{equation}
\begin{split}
N_{\mathrm{prep}} &= n_1,\\
N_{\mathrm{CU}} &= n_1,\\
N_{\mathrm{QFT,local}} &= n_1,\\
N_{\mathrm{CPhase}} &= \frac{n_1(n_1-1)}{2},\\
N_{\mathrm{Swap}} &= \left\lfloor\frac{n_1}{2}\right\rfloor.
\end{split}
\label{gate_calc}
\end{equation}
Here, $N_{\mathrm{prep}}$ counts the gates that prepare the control register in an equal superposition, one Hadamard gate per qubit or one local Fourier gate $F_{d_c}$ per qudit. $N_{\mathrm{CU}}$ counts the controlled modular multiplication blocks. The remaining three terms count gates in the inverse QFT: $N_{\mathrm{QFT,local}}$ counts one local inverse Fourier gate per qudit or qubit, $N_{\mathrm{CPhase}}$ counts one controlled-phase gate per pair of qudits or qubits, and $N_{\mathrm{Swap}}$ counts the swaps that reverse the qubit or qudit order. Summing these contributions gives the total gate count
\begin{equation}
N_{\mathrm{gates}}
=3n_1+\frac{n_1(n_1-1)}{2}
+\left\lfloor\frac{n_1}{2}\right\rfloor.
\label{eq:gate_count}
\end{equation}

Figure~\ref{Gates} shows why it is useful to consider qudits ($d_c>2$) beyond qubits ($d_c=2$). For $N=21$, increasing $d_c$ from $2$ to $8$ reduces the size of the control register from nine qubits to three eight-dimensional qudits and lowers the estimated gate count from $67$ to $13$. Most of this reduction comes from the controlled-phase gates in the inverse QFT. The gate count decreases in steps because it depends on the register size $n_1$; hence, increasing $d_c$ reduces the count only when it allows a smaller register. In practice, higher-dimensional Fourier gates and controlled modular multiplications may require more physical resources per operation. The preferred dimension of the qudits for an end-to-end implementation depends on the trade-off between the reduction in gate count and the physical cost of implementing those gates.

We next ask how small the control register can be at a given qudit dimension $d_c$ while satisfying the phase-resolution requirement for order finding. For each $N$ and $d_c$, Fig.~\ref{3dplotgates} shows the dimension $Q_c=d_c^{n_1}$ obtained with the smallest register size $n_1$ satisfying $Q_c\geq N^2$. If we fix the register size at four qudits, the smallest qudit dimension that meets this condition is $d_c=\lceil\sqrt{N}\rceil$, highlighted in the figure. For $N=21$, four five-dimensional qudits replace nine qubits, although the total dimension increases from $512$ to $625$. For $N=35$, four six-dimensional qudits replace eleven qubits and also reduce the total dimension from $2048$ to $1296$. Thus, different choices of $d_c$ can reduce the size of the control register while leaving different amounts of computational space above the required dimension $N^2$.

\begin{table}[htb]
\caption{Estimated gate counts for qubit and four-qudit control registers. Each controlled modular operation counts as one operation per control qubit or qudit.}
\label{tab:gate_count_comparison}
\centering
\begin{ruledtabular}
\begin{tabular}{c cc cc}
 & \multicolumn{2}{c}{Qubits ($d_c=2$)}
 & \multicolumn{2}{c}{Four qudits ($n_1=4$)}\\
 $N$ & $n_1$ & Gates & $d_c$ & Gates\\ \hline
 15  & 8  & 56  & 4  & 20\\
 21  & 9  & 67  & 5  & 20\\
 35  & 11 & 93  & 6  & 20\\
 55  & 12 & 108 & 8  & 20\\
 105 & 14 & 140 & 11 & 20
\end{tabular}
\end{ruledtabular}
\end{table}

To quantify the gate count for the four-qudit registers highlighted in Fig.~\ref{3dplotgates}, Table~\ref{tab:gate_count_comparison} compares these registers with the corresponding qubit implementations and extends the comparison to $N=55$ and $105$. In our model, a control register of size $n_1=4$ requires $20$ gates. As $N$ increases from $15$ to $105$, the qubit gate count rises from $56$ to $140$, while the four-qudit register meets the size condition by increasing the qudit dimension $d_c$ from $4$ to $11$. The reduction in gate count grows from a factor of $2.8$ to a factor of $7$ across these examples. Whether the larger reduction is advantageous in practice depends on the physical cost of operating at the required qudit dimension in the control register. For $N=15$ and $35$, $d_c=\lceil\sqrt{N}\rceil$ also aligns the Fourier peaks for every base, because $d_c^4$ is a multiple of $\lambda(N)$. For $N=21$, $55$, and $105$, four qudits with $d_c=6$, $10$, and $12$ satisfy Eq.~\eqref{Q_bed} and give $d_c^4$ as a multiple of $\lambda(N)=6$, $20$, and $12$, so they achieve this alignment at the same count of $20$ gates.

Figures~\ref{Gates} and~\ref{3dplotgates} show that increasing $d_c$ reduces the estimated gate count when it allows a smaller control register to satisfy $Q_c\geq N^2$. The largest reduction comes from the controlled-phase gates in the inverse QFT. Table~\ref{tab:gate_count_comparison}, in contrast, illustrates the trade-off at a fixed register size.
For a fixed qudit dimension $d_c$ in the control register, the register-size condition gives a complementary comparison. As $N$ grows, the qubit control register requires approximately $\log_2 d_c$ times as many qubits as the qudit register requires qudits. Since the leading term in Eq.~\eqref{eq:gate_count} is quadratic in $n_1$, the ratio of the estimated qubit to qudit gate counts approaches $(\log_2 d_c)^2$. Thus, our gate-count model gives a smaller leading prefactor for the qudit encoding. At fixed $d_c$, the algorithm retains the polynomial-time scaling of Shor's algorithm~\cite{shor1997}. For an end-to-end implementation, the choice of $d_c$ depends on whether this reduction outweighs the physical cost of the higher-dimensional Fourier gates and controlled modular multiplications. Gate fidelity is also relevant to this choice. Next we study how logical gate errors affect the probability of finding the order in the qubit and qudit implementations.

\begin{figure*}[t]
    \centering
    \includegraphics[width=1\linewidth]{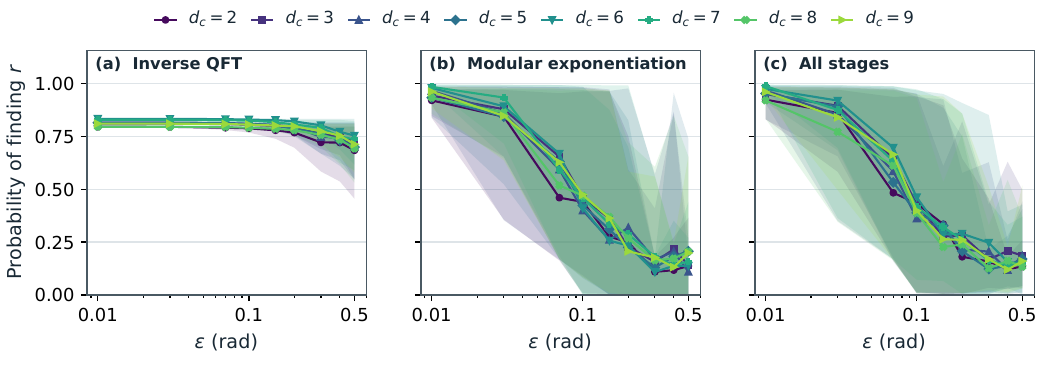}
    \caption{Order-finding probability versus logical error amplitude $|\epsilon|$ for $N=21$ and $a=11$. Errors act during (a) the inverse QFT, (b) modular exponentiation, or (c) all three stages, including preparation. Colors and markers denote the qudit dimension $d_c$ in the control register. For each $d_c$ and $|\epsilon|$, the line gives the mean probability over $50$ error realizations. The lower and upper edges of the shaded region give the smallest and largest probabilities observed at that point. A wider band indicates that the probability of finding $r$ varies more strongly with the choice of error generator at the same error amplitude.}
    \label{error-gates}
\end{figure*}

\subsection{Errors \label{section_error}}
The hybrid implementation requires a smaller control register and fewer gates in our model. The next question is whether these reductions also make the order-finding probability less sensitive to logical gate errors. For $N=21$ and $a=11$, we apply the error model in Eqs.~\eqref{e-1}--\eqref{e-2} to each stage separately and then to all three stages together. At each error amplitude $\epsilon$ and qudit dimension $d_c$ in the control register, we perform 50 runs, varying the Pauli generator for qubits and the powers of the generalized Pauli operators in Eq.~\eqref{P_error} for qudits. The lines in Fig.~\ref{error-gates} show the mean probability over these runs, and the shaded bands span the minimum and maximum over the runs.

When errors act only during the inverse QFT, the order-finding probability decreases most strongly for $d_c=2$ [Fig.~\ref{error-gates}(a)]. The same trend appears for errors during register preparation (Fig.~\ref{app:prep}). For these two stages, some qudit registers retain a higher probability than the qubit register as $\epsilon$ increases. For errors during modular exponentiation, the probability decreases for all dimensions studied, with the qubit register lowest near $|\epsilon|\approx0.07$ and no consistent ordering at larger $|\epsilon|$ [Fig.~\ref{error-gates}(b)]. When errors act during all three stages, the full-circuit curves are dominated by the contributions from the modular exponentiation, and increasing $d_c$ gives no systematic improvement in the probability of finding the order [Fig.~\ref{error-gates}(c)].
For this instance, increasing the qudit dimension in the control register reduces the estimated gate count, while its effect on error sensitivity depends on which gates are affected. The smaller loss observed for preparation and the inverse QFT does not translate into a consistent improvement for the full circuit. The practical choice of $d_c$ depends on both the reduction in gate count and the fidelities achievable for the higher-dimensional operations.

\section{Conclusion and outlook\label{sec_conc}}

In this work, we investigated how the choice of register encoding affects the order-finding probability, gate count, and sensitivity to logical errors in Shor's algorithm. Once the target register can represent all possible values for finding the period, varying the qudit dimension in the target register keeps the control-register measurement probabilities unchanged. Hence, we kept qubits in the target register and studied the effect of using qudits in the control register. For $N=35$, four six-dimensional control qudits find the order with a mean probability comparable to that of eleven control qubits. For $a=17$, the smaller register also represents all twelve Fourier peaks exactly because its dimension $6^4=1296$ is a multiple of the order $r=12$. This example shows that a suitable qudit dimension can reduce the size of the control register while improving how accurately it represents the phases used to recover the order.

The smaller control register at suitable qudit dimensions also reduces the estimated gate count. Within the model of Eq.~\eqref{gate_calc}, four qudits with $d_c=\lceil\sqrt{N}\rceil$ reduce the count from $56$ to $20$ operations for $N=15$ and from $140$ to $20$ for $N=105$. The largest reduction comes from the controlled-phase gates in the inverse QFT, whose number grows quadratically with the size of the control register. In the logical-error simulations for $N=21$ and $a=11$, some qudit registers also had a higher order-finding probability when errors acted during preparation or the inverse QFT. Errors during modular exponentiation produced a comparable loss across the dimensions studied, and the full circuit showed no systematic improvement in noise tolerance. Therefore, the practical choice of $d_c$ depends on how the reduction in gate count compares with the cost and fidelity of the higher-dimensional gates.

A natural next step is to decompose the Fourier gates and controlled modular multiplications into native gates for a specific platform. Our resource study of a hybrid algorithm for integer programming distinguished Clifford and non-Clifford gates~\cite{goswami2026resource}. For fault-tolerant order finding, this comparison should also include the cost of synthesizing phase rotations to the required precision. This raises a specific question for Shor's algorithm: can a qudit encoding simplify the implementation of the controlled modular multiplications, in addition to reducing their number?
More generally, the register-by-register comparison used here can be applied to other quantum algorithms in which different registers perform different tasks. Systematically varying the qudit dimension of each register independently and comparing the resources required at a given success probability can show which parts of an algorithm benefit from qudits and which can retain a qubit encoding.

\begin{acknowledgments}
This work is funded by the German Federal Ministry of Education and Research within the funding program “Quantum Technologies - from basic research to market” under Contract No. 13N16138.
\end{acknowledgments}

\bibliography{bibliography}

\onecolumngrid
\appendix
\section{Supporting figures}

\begin{figure}[h]
    \centering
    \includegraphics[width=0.8\linewidth]{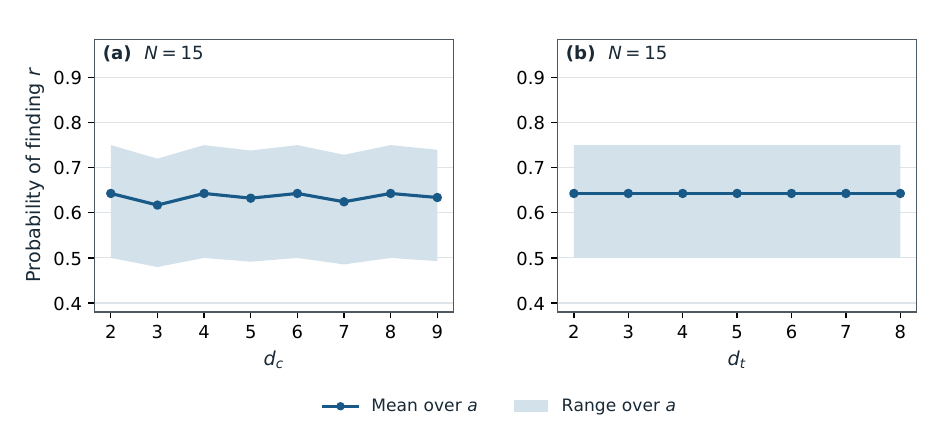}
    \caption{Probability of finding $r$ for $N=15$ as a function of (a) the qudit dimension $d_c$ in the control register and (b) the qudit dimension $d_t$ in the target register. The line gives the mean over the $7$ bases $a$ coprime to $15$, and the shaded band spans the minimum and maximum. The mean varies slightly with $d_c$ and remains constant across the values of $d_t$ studied.}
    \label{app:reg15}
\end{figure}

\begin{figure}[h]
    \centering
    \includegraphics[width=0.8\linewidth]{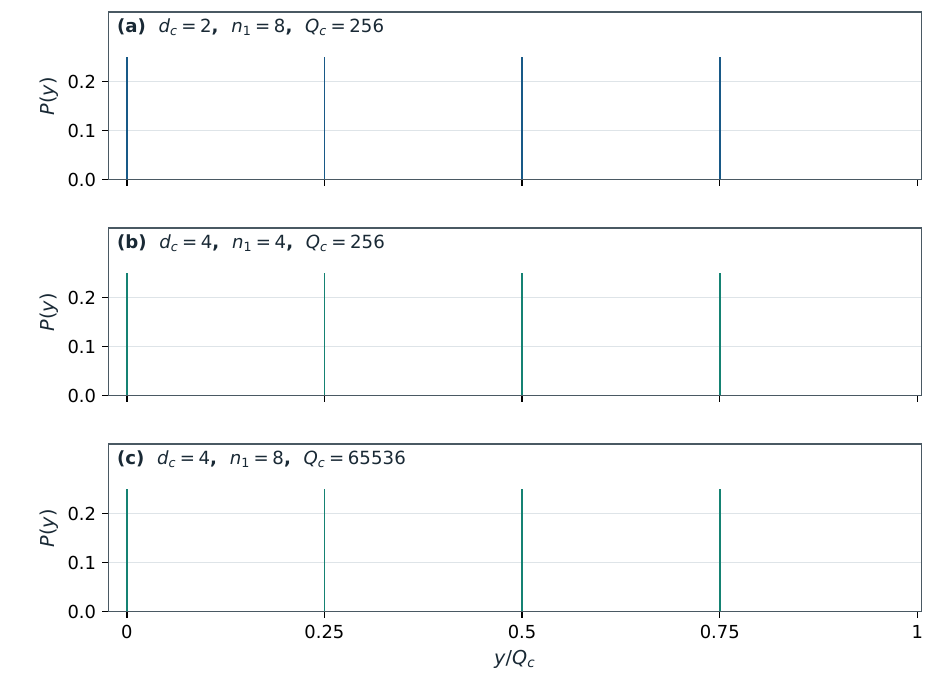}
    \caption{Control-register measurement probability $P(y)$ as a function of $y/Q_c$ for $N=15$ and $a=7$ ($r=4$). Eight control qubits and four four-dimensional control qudits both give $Q_c=256$. Using eight four-dimensional control qudits gives $Q_c=65536$. Since $r=4$ divides both values of $Q_c$, all three registers give peaks at the same four phases, each with probability $1/4$.}
    \label{DistN15}
\end{figure}

For $N=15$, Fig.~\ref{app:reg15} shows how the probability of finding $r$ changes when the qudit dimension of each register is varied independently. Figure~\ref{DistN15} shows why different control registers can give the same Fourier peaks for a given $a$.

\begin{figure*}[h]
    \centering
    \includegraphics[width=0.8\linewidth]{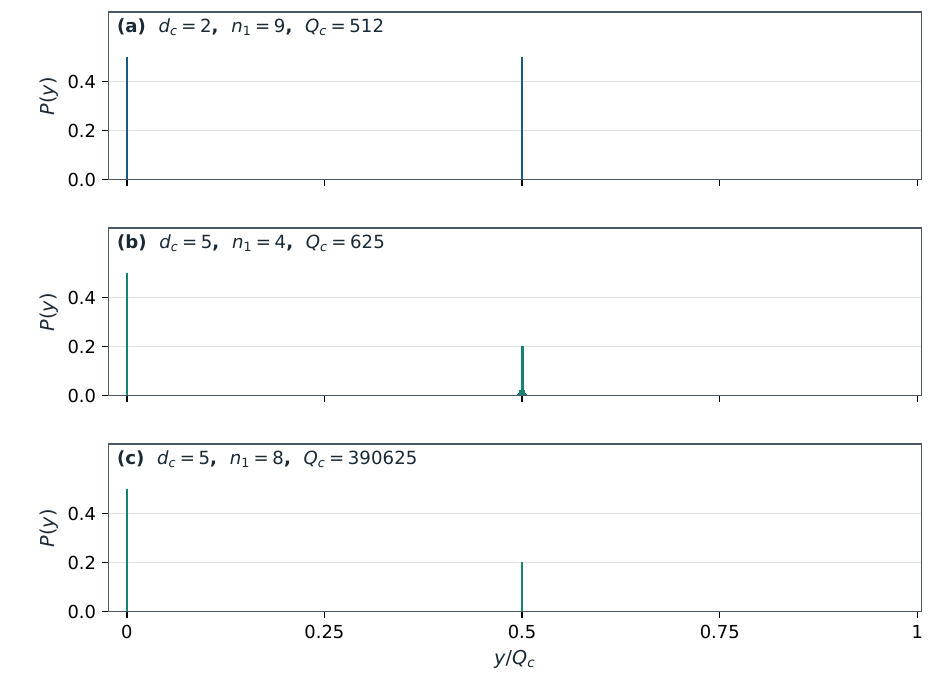}
    \caption{Control-register measurement probability $P(y)$ as a function of $y/Q_c$ for $N=21$ and $a=13$ ($r=2$). For $Q_c=512$, the phase $1/2$ corresponds to the outcome $y=256$. For $Q_c=625$ and $390625$, the phase lies halfway between two neighboring outcomes. Increasing $n_1$ brings these outcomes closer to $1/2$ on the $y/Q_c$ axis.}
    \label{DistN21a13}
\end{figure*}

\begin{figure}[h]
    \centering
    \includegraphics[width=0.8\linewidth]{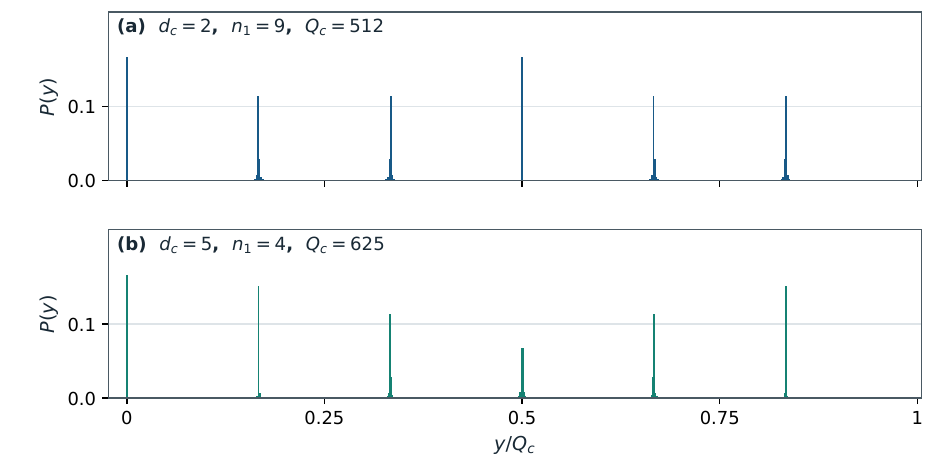}
    \caption{Control-register measurement probability $P(y)$ as a function of $y/Q_c$ for $N=21$ and $a=19$ ($r=6$). Both encodings resolve six peaks. The phase $1/2$ coincides with a measurement outcome in the qubit control register. In the register of five-dimensional control qudits, it lies between two outcomes, giving a lower central peak.}
    \label{DistN21a19}
\end{figure}

\begin{figure}[ht]
    \centering
    \includegraphics[width=0.8\linewidth]{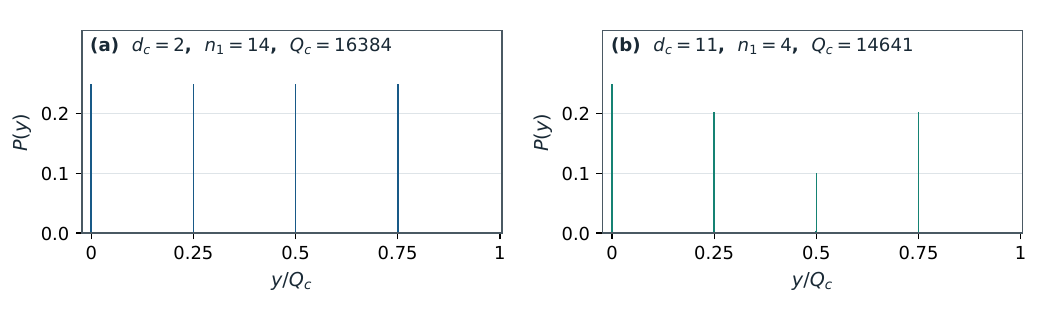}
    \caption{Control-register measurement probability $P(y)$ as a function of $y/Q_c$ for $N=105$ and $a=22$ ($r=4$). For fourteen control qubits, $Q_c=2^{14}=16384$ is a multiple of four, giving four equally weighted peaks. Four eleven-dimensional control qudits give $Q_c=11^4=14641$, or $1743$ fewer basis states. All four peaks remain visible, although the three nonzero phases lie between measurement outcomes.}
    \label{DistN105}
\end{figure}

For $N=21$, changing $a$ from $13$ to $19$ increases the order from two to six (Figs.~\ref{DistN21a13} and~\ref{DistN21a19}). The phase $1/2$ occurs in both cases, so its peak shows how the same phase is represented by control registers of even and odd dimension.
For the larger instance $N=105$, the four-peak structure remains visible with fewer control qudits even when the peak positions do not all coincide with measurement outcomes (Fig.~\ref{DistN105}). 

\begin{figure}[ht]
    \centering
    \includegraphics[width=0.8\linewidth]{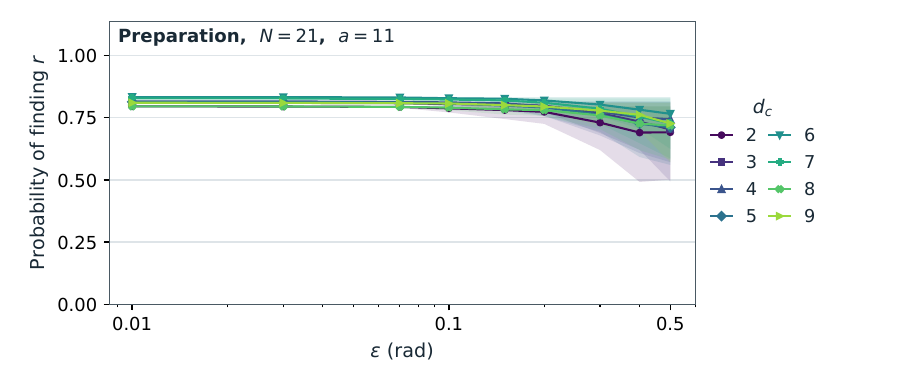}
    \caption{Probability of finding $r$ as a function of the coherent error amplitude $|\epsilon|$ for $N=21$ and $a=11$. Errors act only during control-register preparation. Lines give the mean over $50$ runs, and the shaded bands span the minimum and maximum over these runs. Over the amplitudes studied, the largest decrease in probability occurs for $d_c=2$.}
    \label{app:prep}
\end{figure}

\begin{figure*}[!ht]
    \centering
    \includegraphics[width=.90\linewidth]{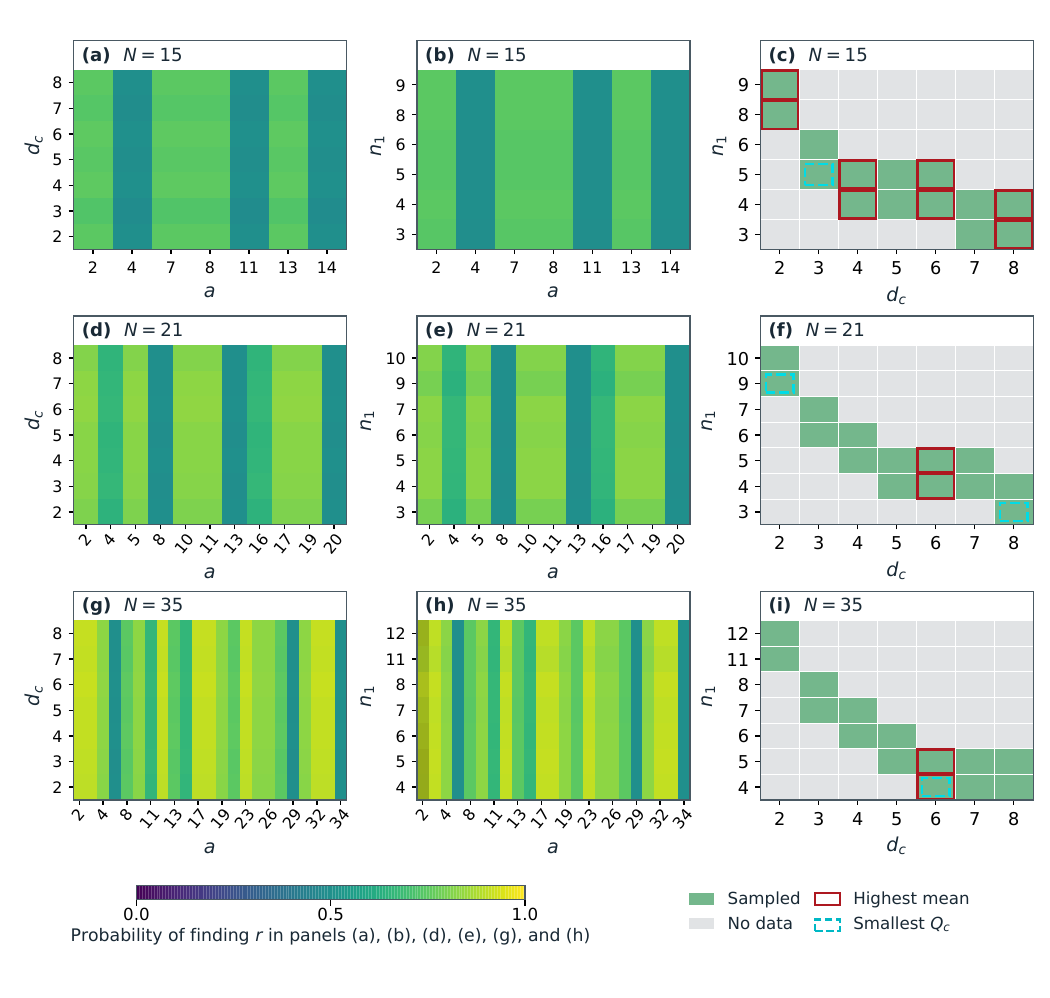}
    \caption{Probability of finding $r$ for $N=15$ (a--c), $N=21$ (d--f), and $N=35$ (g--i). Panels (a), (d), and (g) show how the probability varies with $d_c$ for each base $a$, while panels (b), (e), and (h) show how it varies with $n_1$. These six panels share the probability color bar. Panels (g) and (h) show all $23$ sampled bases, with every other base labeled. In panels (c), (f), and (i), green cells mark sampled configurations $(d_c,n_1)$, and gray cells mark configurations outside the sampled set. Solid red outlines mark all configurations with the highest mean probability over the bases $1<a<N$ coprime to $N$. Dashed cyan outlines mark the smallest sampled control-register dimension $Q_c$ satisfying Eq.~\eqref{Q_bed}. For $N=35$, $(d_c,n_1)=(6,4)$ and $(6,5)$ share the highest mean, and $(6,4)$ also gives the smallest $Q_c$.}

    \label{Heat}
\end{figure*}

Figure~\ref{app:prep} complements the comparison in Fig.~\ref{error-gates} by isolating the effect of coherent errors during control-register preparation. Figure~\ref{Heat} compares the probability of finding $r$ for individual values of $a$ with the mean over $a$.

\end{document}